\documentclass[a4paper, 11pt]{article}

\usepackage{multicol}
\usepackage{mathtools, amssymb}
\usepackage{setspace}
\usepackage{enumitem}
\usepackage[english]{babel}
\addto{\captionsenglish}{%

}

\usepackage{geometry}

\usepackage{times} % Optional: Times New Roman font
\usepackage[utf8]{inputenc}
\usepackage{graphicx} 
\usepackage{float}
\usepackage{amsmath}
\usepackage{authblk}
\usepackage{xcolor}
\usepackage{comment}
\usepackage[
    backend=biber,
    style=numeric-comp,
    sorting=none,
    giveninits=true
]{biblatex}
\usepackage{siunitx}
\usepackage{physics}
\usepackage{hyperref}

\newcommand{\Var}{\text{Var}}
\newcommand{\Cov}{\text{Cov}}

\title{No-go theorem in phase estimation\\- An approach based
on mode correlations and quantum coherence}

\author[1]{S.\ Ajay}
\author[2]{J.\ Prabhu Tej}

\affil[1,2]{\textit{Department of Physics, Faculty of Natural Sciences, 
MS Ramaiah University of Applied Sciences, Bengaluru, India-560058}}

\affil[]{\textit{ajaysrinivasalu@gmail.com,}\hspace{0.5cm}\textit{$^2$prabhutej.j@gmail.com}}

\date{\today}

\begin{document}
\maketitle

\begin{abstract}
 In this work, we study the no-go theorem established by Takeoka \emph{et al.} [Phys Rev
A 96, 052118 (2017)] from a quantum optics perspective, using (i) mode correlations and (ii)
second-order optical coherence functions which are regarded as physical resources in optical
quantum metrology. We demonstrate that for a general pure single-mode quantum state as one
of inputs, with the other as vacuum in an unbalanced Mach-Zehnder interferometer, the phase
sensitivity does not surpass the shot noise limit (SNL). Our approach explicitly demonstrates that the phase sensitivity is independent of photon statistics of the input state, modal entanglement of the probe state, and intermode and intramode quantum
coherence functions,  thereby restricting the phase sensitivity to SNL. Furthermore, we compute
the phase sensitivity using error propagation formula for two-mode and single-mode intensity
measurements schemes and show that although phase sensitivity here depends on the photon
statistics of the input state, no input state can improve phase sensitivity better than the SNL. We also address the phase sensitivity in the case of phase shift present in only one
arm of the interferometer, referred to as the single-parameter phase estimation. 
\textcolor{black}{For this case, our method allows us to identify the resources in input state to beat SNL.}
\end{abstract}

\begin{multicols}{2}
\section{Introduction}
\label{sec:intro}
Quantum metrology~\cite{giovannetti2004quantum, 
giovannetti2006quantum}  represents a burgeoning domain within quantum 
technologies~\cite{gallop2009fundamental, pirandola2018advances, 
barbieri2022optical}, which focuses on precision measurement of 
physical parameters that surpass the limitations imposed 
by classical estimation theory. Its applications are diverse, encompassing 
the detection of gravitational waves~\cite{abbott2016observation}, 
gravimeters~\cite{menoret2018gravity}, atomic clocks~\cite{boulder2021frequency}, 
quantum imaging and sensing~\cite{dowling2014quantum, sharma2024super}, and 
quantum accelerometers~\cite{kramer2014darpa}, among others.
Quantum metrology concerns itself with measurement processes utilizing 
quantum mechanical protocols to achieve precision better
than that obtained with classical resources. In the recent years this field has 
gathered more attention and has made significant 
advance in terms of both theory and experiments~\cite{giovannetti2011advances, 
demkowicz2015quantum, polino2020photonic}.
A standard quantum metrology protocol involves the preparation of a quantum probe 
state, the encoding of the parameter onto the probe state, and the implementation of 
an appropriate measurement scheme to estimate the unknown parameter.

In optical quantum metrology, Mach-Zehnder interferometry 
serves as a theoretical tool \cite{demkowicz2015quantum}. 
It serves as a test bed for numerous experiments from 
quantum foundations to quantum technologies.
It has been used for demonstrating quantum 
interference~\cite{ataman2016spying}, delayed choice 
issue~\cite{ataman2014complementarity}, 
interaction free measurement~\cite{elitzur1993quantum}
and many more. The primary physical parameter of 
interest here is the phase difference between the 
two arms of the interferometer. Using a classical light resource, the 
best precision one can obtain is referred to as the standard quantum 
limit or the shot noise limit (SNL) and is defined as 
\begin{equation}
\Delta \varphi_\text{SNL}=\dfrac{1}{\sqrt{N}},
\end{equation}
where $N$ is the average photon number input to the
interferometer. Only using nonclassical resource, can one 
obtain a phase sensitivity better than SNL. Phase sensitivity enhanced by a 
factor of $\sqrt{N}$ is referred to as the Heisenberg limit (HL) 
and is defined as
\begin{equation}
\Delta \varphi_\text{HL}=\dfrac{1}{N}.
\end{equation}
\textcolor{black}{The problem of phase difference estimation in MZI has been
extensively studied and reported in literature.
Phase estimation in MZI using two-mode squeezed coherent state,
where intensity difference detection has been employed~\cite{liu2023enhancement}.
With coherent input and homodyne detection, phase estimation with
photon recycling has been proposed~\cite{li2023enhanced}.
 Single and two parameter phase estimation in MZI using intensity difference,
single mode intensity and balanced homodyne utilizing SU(2) spin coherent and
SU(1,1) coherent states has been reported~\cite{abdellaoui2024quantum, 
abouelkhir2025enhancing}. Further, using SU(1,1) coherent states in a
network of $N$ MZI, distributed quantum phase sensing has been 
studied~\cite{boulifa2026distributed}.
Phase sensitivity measurement for different probe states have been studied
\cite{dowling2008quantum, pezze2008mach, holland1993interferometric, joo2011quantum,
eaton2021, lang2013, lang2014, carranza2012photon, wang2018two, 
birrittella2014quantum}.}

Quantum Fisher information which quantifies phase sensitivity
can be expressed in terms of quantum correlation parameters namely 
intramode correlations described by photon statistics and intermode correlations
described by mode entanglement in order to study the role of correlations in 
quantum phase estimation~\cite{sahota2015quantum}.
Field intensity of the probe state described by mean photon number
and detection correlations described by Glauber's coherence 
functions are regarded as physical resources in optical metrology and 
thus they determine metrological performance~\cite{sahota2016physical}.

C.\ M.\ Caves has reported that when coherent light is introduced into 
one port and a squeezed vacuum state replaces the 
vacuum state in the other port, the phase sensitivity surpasses the 
SNL~\cite{caves1981quantum}. Takeoka \emph{et al.} 
theoretically demonstrated a no-go theorem using quantum Fisher 
information analysis~\cite{takeoka2017fundamental}.\\ 
\textbf{No-go theorem}\\
\textit{When one of the inputs of the unbalanced Mach-Zehnder Interferometer 
is supplied with a vacuum, the best achievable phase sensitivity remains shot noise 
limited, regardless of the nature of the input light state in the other input or the 
measurement strategy employed.} 

However, this theorem does not apply when the phase shift occurs in only 
one path of the interferometer~\cite{takeoka2017fundamental, 
zhang2022sub}, and measuring the phase difference necessitates 
an external reference beam~\cite{jarzyna2012quantum}. 
The no-go theorem is particularly noteworthy because, even when 
a nonclassical light source is utilized in one of the inputs, 
the phase sensitivity is no better than SNL, thus not providing any 
quantum advantage.  
 
In this work, we approach this problem using quantum correlation 
parameters and quantum coherence function, established in 
Ref.~\cite{sahota2015quantum, sahota2016physical},
to explicitly see why nonclassicality plays no role when one input is vacuum state.
The no-go theorem is viewed from a quantum optics perspective and we provide 
proofs for the same based on (i) mode correlations and (ii) second-order 
optical coherence functions, to show that the normalized correlation 
parameter relation to the photon statistics of the input state, and 
equality of intermode and intramode intensity correlations is 
responsible for restricting the phase sensitivity to SNL.  
We shall also evaluate phase sensitivity by utilizing two-mode and single-mode 
intensity measurement schemes, when one input is vacuum, to show that they can 
attain the quantum Cram\'er-Rao bound. We shall also see how phase sensitivity can 
surpass SNL when phase shift is present in only one arm of the MZI and the role played by 
Mandel Q-parameter and quantum coherence function.
%--------------------------------------------

The paper is structured as follows.
In Sec.~(\ref{sec:model}), we describe the model adopted,
 including description of MZI, quantum Cram\'er-Rao
bound, mode correlations and quantum coherence 
functions, and its connection with phase estimation.
In Sec.~(\ref{sec:nogo}), we present the no-go theorem
using mode correlations and quantum coherence approach.
In Sec.~(\ref{sec:detectionscheme}), we evaluate the phase
sensitivity using error propagation formula for two-mode
and single-mode intensity measurement detection scheme
and show the dependence of phase sensitivity on transmittance
of initial beam splitter transmittance and phase shift parameter.
In Sec.~(\ref{sec:pssa}) we evaluate and analyze the phase sensitivity
when the phase shift is present in the single arm of the interferometer. 
Finally, we summarize our findings and discuss their implications 
in Sec.~(\ref{sec:conclusions}), with additional technical 
details provided in the appendix.
%-------------------------------------------------------------------------------------------
\section{Theoretical Model}
\label{sec:model}
\subsection{Mach-Zehnder interferometer}
\begin{figure}[H]
\centering
\includegraphics[width=0.5\textwidth]{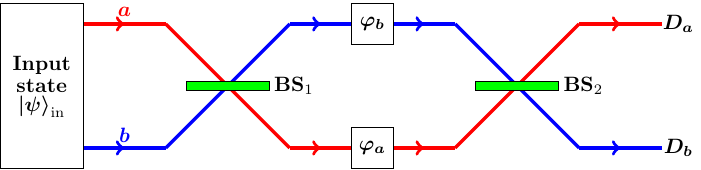}
\caption{(color online) The schematic of the Mach-Zehnder interferometer (MZI) 
setup is presented. It comprises two distinct paths for the input state 
$\ket{\psi}_\text{in}$ which are denoted by modes 
$a$ and $b$. Path $a$ is represented in red, while path $b$ is depicted 
in blue. The first and second beam splitters are labeled as BS$_1$ and 
BS$_2$, respectively. Phase shifts are indicated by $\varphi_a$ and 
$\varphi_b$ along modes $a$ and $b$. Finally, the light in the two paths 
is detected by $D_a$ and $D_b$.}
\label{fig:1}
\end{figure}
The Mach-Zehnder interferometer 
(MZI) is classified as an SU(2) 
type interferometer \cite{yurke19862}, comprising passive optical 
elements. Ideally, the average 
photon number remains conserved. Figure (\ref{fig:1}) illustrates 
the schematic of a typical MZI.

The two paths of the MZI are characterized 
by modes $a$ and $b$, utilizing 
the annihilation operators $\hat{a}$ and $\hat{b}$, respectively. 
The linear transformations within the MZI 
are represented by the generators of the SU(2) algebra in the 
Schwinger representation \cite{yurke19862}:
\begin{align}
& \hat{J}_x=\dfrac{1}{2}(\hat{a}^{\dagger}\hat{b}+\hat{a}\hat{b}^{\dagger}),\\
& \hat{J}_y=\dfrac{i}{2}(\hat{a}\hat{b}^{\dagger}-\hat{a}^{\dagger}\hat{b}),\\
& \hat{J}_z=\dfrac{1}{2}(\hat{a}^{\dagger}\hat{a}-\hat{b}^{\dagger}\hat{b}).
\end{align}
A unitary operator which represents a general unbalanced 
beam splitter (BS) transformation is
\begin{equation}
\hat{B}_T=\exp({i\,\omega\hat{J}_x}),
\end{equation}
where $T= \cos^{2}(\omega/2)$ is its transmittance with $0~\le~T~\le~1$
(or $0~\le~\omega~\le~\pi$). 
The beam splitter is said to be balanced when $T=1/2$
 ($\omega=\pi/2$).
In the MZI setup we consider, BS$_1$ is taken to be an
unbalanced BS. 
We shall consider BS$_2$ to be balanced.
The unitary operator which
encodes the phase shift on the probe state (input state 
after BS$_1$) is   
\begin{equation}
\hat{U}=\exp(i\varphi_d\hat{J}_z) \exp(i\varphi_s \hat{J}_0).
\end{equation}
Here $\hat{J}_0=\frac{1}{2}(\hat{a}^\dagger \hat{a}+\hat{b}^\dagger \hat{b})$.
When the initial beam splitter (BS) configuration deviates from a 50:50 ratio, the 
parameter estimation problem must be regarded as a multiparameter 
problem~\cite{lang2013}. 
This involves two parameters: the phase difference, denoted as 
$\varphi_d=|\varphi_a-\varphi_b|$, 
and the phase sum, represented by $\varphi_s=\varphi_a+\varphi_b$. 
\subsection{Quantum Cramér-Rao bound}
In the context of 
multiparameter estimation, the quantum Cramér-Rao bound 
\cite{braunstein1994statistical, braunstein1996generalized} 
is expressed as a matrix inequality~\cite{lang2013, liu2020quantum}:
\begin{equation}
\Sigma \ge \mathcal{F}^{-1},
\label{eqn:QCRB}
\end{equation}
where $\Sigma$ is the covariance matrix of the estimators
\begin{equation}
\Sigma=
\begin{pmatrix}
\Var (\varphi_s) & \Cov (\varphi_s, \varphi_d) \\
\Cov (\varphi_s, \varphi_d) & \Var (\varphi_d)
\end{pmatrix}
\end{equation}
and $\mathcal{F}$ is the quantum Fisher
information matrix (QFIM) given by
\begin{equation}
\mathcal{F}=
\begin{pmatrix}
\mathcal{F}_{ss} & \mathcal{F}_{sd} \\
\mathcal{F}_{ds} & \mathcal{F}_{dd}
\end{pmatrix}.
\end{equation}
The elements of QFIM are defined as
\begin{equation}
\mathcal{F}_{ij}=4[\langle \hat{g}_i \hat{g}_j \rangle- 
\langle \hat{g}_i \rangle  \langle \hat{g}_j \rangle],
\quad (i, j= s, d).
\end{equation}
$\hat{g}_s=\frac{1}{2}(\hat{a}^\dagger \hat{a}+\hat{b}^\dagger \hat{b})$
and $\hat{g}_d=\frac{1}{2}(\hat{a}^\dagger \hat{a}-\hat{b}^\dagger \hat{b})$
are the generators of the unitary representing phase sum and 
phase difference respectively.

The elements of QFIM can be expressed in terms of 
variance of the photon number operator of the probe state
$\hat{n}_a=\hat{a}^\dagger \hat{a}$ and 
$\hat{n}_b=\hat{b}^\dagger \hat{b}$ along modes
$a$ and $b$ respectively as
\begin{align}
& \mathcal{F}_{ss}=\Var (\hat{n}_a+\hat{n}_b), \label{eqn:Fss}\\
& \mathcal{F}_{dd}=\Var (\hat{n}_a-\hat{n}_b),\label{eqn:Fdd}\\
& \mathcal{F}_{sd}=\mathcal{F}_{ds}=\Var (\hat{n}_a)-
\Var (\hat{n}_b). \label{eqn:Fsd}
\end{align}
In this work, we are concerned only on estimating
the lower bound on the uncertainty of phase difference
$\varphi_d$.
Using \eqref{eqn:QCRB}, the lower bound on $\Delta \varphi_d$
is 
\begin{equation}
\Delta \varphi \ge \sqrt{\dfrac{\mathcal{F}_{ss}}{\mathcal{F}_{ss}
\mathcal{F}_{dd}-\mathcal{F}_{sd}\mathcal{F}_{ds}}}.
\label{eq:qcrb}
\end{equation}
We shall drop the subscript of $\varphi_d$ and simply denote
it by $\varphi$.

\textcolor{black}{In the quantum Cram\'er-Rao inequality $\Sigma \ge \mathcal{F}^{-1}$, 
QFIM $\mathcal{F}$ is generally assumed to be invertible. However, when $\mathcal{F}$ is 
singular, as in the case of Fock state,  not all unknown parameters 
are independent and therefore cannot be estimated simultaneously. 
In such cases one should first identify the set of parameters that are
independent, then calculate the corresponding QFIM for those 
parameters~\cite{liu2020quantum, note1}.}

For path symmetric probe states, one gets $\mathcal{F}_{sd}=0$,
this implies
\begin{equation}
\Delta \varphi \ge \dfrac{1}{\sqrt{\mathcal{F}_{dd}}}.
\end{equation}
Hence in this case, the problem can be treated as a single
parameter problem requiring to evaluate only the element
of QFIM corresponding to the phase difference.

In the scenario of asymmetric single parameter phase estimation
\cite{ataman2020}, i.e., phase shift occurring in single arm,
$\varphi_a=0$ and $\varphi_b=\varphi$,
the phase is estimated with respect to an external phase reference
and the corresponding Cram\'er-Rao bound is 
$\Delta \varphi~\ge~1/\sqrt{F_\text{sp}}$,
where 
$F_\text{sp}=\mathcal{F}_{ss}+\mathcal{F}_{dd}-2\mathcal{F}_{sd}$
~\cite{mishra2022}.

The phase sensitivity can be also be obtained by a detection scheme
by measuring an observable which is represented by the 
Hermitian operator $\hat{O}$. Using error propagation formula, 
phase sensitivity is given by \cite{ataman2018phase}
\begin{equation}
\Delta \varphi=
\dfrac{\Delta \hat{O}}{|\pdv*{\langle \hat{O}\rangle}{\varphi}|},
\end{equation}
where $\Delta \hat{O}$ is standard deviation of the observable
$\hat{O}$.
\subsection{Phase sensitivity as a function of mode correlations}
The correlations within each mode are characterized by the intramode
correlation, described by the Mandel Q-parameter
\cite{mandel1979sub}
which is defined by
\begin{equation}
Q=\dfrac{\Delta^2 \hat{n}}{\langle \hat{n} \rangle}-1.
\end{equation} 
$\hat{n}$ is the photon number operator.
It signifies the photon statistics of the state.
For $Q<0$, $\Delta^2 \hat{n}<\langle \hat{n}\rangle$,
light exhibits sub-Poissionian photon statistics;
for $Q>0$, $\Delta^2 \hat{n}>\langle \hat{n}\rangle$,
light exhibits super-Poissionian photon statistics;
for $Q=0$, $\Delta^2 \hat{n}=\langle \hat{n}\rangle$,
light exhibits Poissionian photon statistics.

For MZI, the intramode correlations of the probe state
for modes $a$ and $b$ are described by \cite{sahota2015quantum}
\begin{equation}
Q_a=\dfrac{\Delta^2 \hat{n}_a}{\langle \hat{n}_a \rangle}-1
\quad \text{and} \quad
Q_b=\dfrac{\Delta^2 \hat{n}_b}{\langle \hat{n}_b \rangle}-1
\end{equation}
respectively.

The correlations between the two paths of the interferometer
is the intermode correlation. This is described by the
normalized correlation parameter $J$ 
\cite{gerry2023introductory, sahota2015quantum} defined as
\begin{equation}
J=\dfrac{\Cov (\hat{n}_a, \hat{n}_b)}{\Delta \hat{n}_a 
\Delta \hat{n}_b}, \quad (-1\le J \le 1).
\end{equation}
$J<0$ indicates anti-correlation, $J>0$ indicates
positive correlation and $J=0$ indicates no mode 
correlation (no path entanglement) between modes
$a$ and $b$ for the probe state.

The relation between quantum Fisher information
(QFI) with intramode and intermode correlations
for MZI has been established by Sahota J. \emph{et al.} 
~\cite{sahota2015quantum}.
Elements of QFIM \eqref{eqn:Fss}, \eqref{eqn:Fdd} and 
\eqref{eqn:Fsd} can be expressed in terms of 
intramode and intermode correlations as
\begin{align}
\mathcal{F}_{dd} = &(Q_a+1)N_a+(Q_b+1)N_b \nonumber \\
                                     &-2J\sqrt{N_a N_b (1+Q_a)(1+Q_b)}, 
\label{eqn:Fdd1}
\end{align}
\begin{align}
\mathcal{F}_{ss} = &(Q_a+1)N_a+(Q_b+1)N_b \nonumber \\
                                    &+2J\sqrt{N_a N_b (1+Q_a)(1+Q_b)},
\label{eqn:Fss1}
\end{align}
\begin{equation}
\mathcal{F}_{sd} =\mathcal{F}_{ds}= (Q_a+1)N_a-(Q_b+1)N_b.
\label{eqn:Fsd1}
\end{equation}
Here $\langle \hat{n}_a \rangle \equiv N_a$ and 
$\langle \hat{n}_b \rangle \equiv N_b$.
For the particular case of path symmetric probe states, 
we have $Q_a=Q_b=Q$ and $N_a=N_b=N/2$. In which case,
equations~\eqref{eqn:Fdd1}, \eqref{eqn:Fss1} and \eqref{eqn:Fsd1} 
reduce to
\begin{align}
&\mathcal{F}_{dd}=N(1+Q)(1-J),\\
&\mathcal{F}_{ss}=N(1+Q)(1+J),\\
&\mathcal{F}_{sd}=0.
\end{align}
For path symmetric probe states, 
to beat the SNL, it
is necessary and sufficient to have
$N(1+Q)(1-J)>N$, which is simplified to
\begin{equation}
J<\dfrac{Q}{1+Q}.
\label{ineq1}
\end{equation}
%------------------------------------------------------------------------------------------------------
\subsection{Phase sensitivity as a function of 
second-order optical coherence function}
The quantum coherence function or the second–order 
optical coherence function (SOCF) 
\cite{glauber1963photon, glauber1963quantum} was 
introduced to interpret the intensity correlation 
measurements performed in the Hanbury Brown–Twiss 
experiment \cite{brown1957interferometry}. 
It characterizes intensity correlations of the radiation 
field and provides information about photon statistics 
and quantum correlations of the optical field.
The SOCF is defined as
\begin{equation}
g^{(2)}(\tau)=\dfrac{\langle \hat{n}_a(t) 
\hat{n}_b(t+\tau)\rangle}{\langle \hat{n}_a(t) \rangle \langle
\hat{n}_b(t+\tau)\rangle},
\end{equation}
where $\hat{n}_a(t)$ is the photon number operator for
the probe state in path $a$, measured at time $t$ and 
$\hat{n}_b(t+\tau)$ is the photon number operator
for the probe state in path $b$, measured at time $t+\tau$.
Here, $\tau$ is the time delay in measuring the photon
number in both the paths.

In particular, the zero–delay SOCF 
characterizes the photon number statistics and the 
temporal correlations between detection events. 
Its value provides information about the nature of 
photon correlations:
$g^{(2)}(0)>1$, photons arrive in bunches (photon bunching);
 $g^{(2)}(0)<1$, photons arrive in regular intervals (photon anti-bunching); 
$g^{(2)}(0)=1$, photons arrive randomly (coherent).
\begin{figure}[H]
\centering
\includegraphics[width=0.5\textwidth]{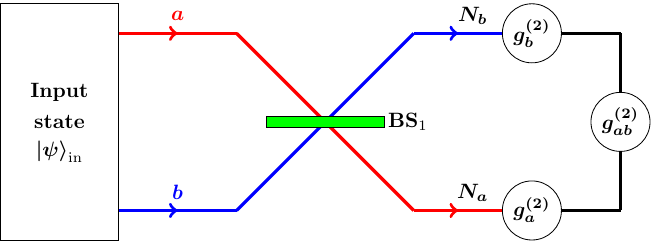}
\caption{Schematic of a MZI illustrating the evaluation 
of intermode and intramode SOCF. 
The output modes of BS$_1$ are characterized through photon number 
measurements $N_a$ and $N_b$, and SOCF ($g_i^{(2)}$ and $g_{ab}^{(2)}$), 
used to quantify the coherence properties of the output fields.}
\label{fig:coh}
\end{figure}
For a MZI, one can further define intramode and intermode 
SOCF for the probe state \cite{sahota2016physical}. 
The intramode SOCF for mode $\hat{i}\,(i=a,b)$ is given by
\begin{equation}
g_i^{(2)}=\dfrac{\langle (\hat{i}^\dagger)^2 
(\hat{i})^2\rangle}{\langle \hat{n}_i \rangle^2}, 
\quad (i= a, b),
\end{equation}
which characterizes photon number fluctuations 
within a single mode. 
The intermode SOCF is defined as \cite{sahota2016physical}
\begin{equation}
g_{a,b}^{(2)}=\dfrac{\langle \hat{n}_a \hat{n}_b \rangle}{\langle 
\hat{n}_a \rangle \langle \hat{n}_b \rangle}
\end{equation}
and quantifies intensity correlations between the two modes
(see figure \ref{fig:coh}).
The relation between QFI with intramode and intermode SOCF for a 
MZI has been established by Sahota \emph{et al.}~\cite{sahota2016physical}.
Elements of QFIM \eqref{eqn:Fss}, \eqref{eqn:Fdd} and 
\eqref{eqn:Fsd} expressed in terms of intramode and intermode
SOCF are
\begin{align}
\mathcal{F}_{ss}
= N &+ N_a^2(g_a^{(2)}-1)+N_b^2(g_b^{(2)}-1)\nonumber \\
        &+2 N_a N_b (g_{a,b}^{(2)}-1), 
\label{eqn:Fss2}
\end{align}
\begin{align}
\mathcal{F}_{dd}
= N &+ N_a^2(g_a^{(2)}-1)+N_b^2(g_b^{(2)}-1)\nonumber \\
        &-2 N_a N_b (g_{a,b}^{(2)}-1), 
\label{eqn:Fdd2}
\end{align}
\begin{equation}
\mathcal{F}_{sd}
= N_a-N_b+N_a^2(g_a^{(2)}-1)
-N_b^2(g_b^{(2)}-1).
\label{eqn:Fsd2}
\end{equation}
For path symmetric probe states, $g^{(2)}_a=g^{(2)}_b=g^{(2)}$, and
equations~\eqref{eqn:Fss2}, \eqref{eqn:Fdd2} and \eqref{eqn:Fsd2} 
reduces to
\begin{align}
&\mathcal{F}_{ss}=N+\dfrac{N^2}{2}(g^{(2)}+g^{(2)}_{ab}-2),\\
&\mathcal{F}_{dd}=N+\dfrac{N^2}{2}(g^{(2)}-g^{(2)}_{ab}),\\
&\mathcal{F}_{sd}=0.
\end{align}
For path symmetric probe states, 
to beat the SNL, it
is necessary and sufficient to have
\begin{equation}
g^{(2)}>g^{(2)}_{a,b}.
\label{ineq:2}
\end{equation}

%---------------------------------------------------------------------------------------------------------------------------------------
\section{No-go theorem based on mode correlations and 
quantum coherence}
\label{sec:nogo}
In this section, we prove that when an arbitrary pure single-mode state 
and vacuum state are injected into an unbalanced MZI, the phase 
sensitivity remains bounded by SNL. 

Consider the input state to the MZI to be 
\begin{equation}
\ket{\psi}_\text{in}=\ket{\xi}_a \otimes\ket{0}_b, 
\end{equation}
where
$\ket{\xi}$ is arbitrary single mode pure state and $\ket{0}$ is the
vacuum state. The probe state will be (see appendix~\ref{evps})
\begin{equation}
\ket{\eta}=\hat{B}_T\ket{\psi}_\text{in}.
\end{equation}
We present two approaches: (i) in terms of intramode and intermode mode correlations, 
and (ii) in terms of second-order optical coherence functions. 
%----------------------------------------------------------
\subsection{Mode correlations  approach to no-go theorem}
\label{subsec:correlation_proof}
%----------------------------------------------------------
We first characterize the probe state $\ket{\eta}$ using the Mandel $Q$-parameter 
and the normalized intermode correlation parameter.

The Mandel Q-parameters of the probe state along paths $a$ and $b$ are
(see appendix~\ref{sec:JandQ})
\begin{equation}
Q_a = T Q_\xi,
\qquad
Q_b = R Q_\xi,
\label{eq:QaQb_main}
\end{equation}
where
\begin{equation}
Q_\xi = \frac{\Var(\hat{a}^\dagger \hat{a})_\xi - N}{N}
\end{equation}
is the Mandel parameter of the input state.
The initial beam splitter redistributes the input photon
fluctuations in the probe state along modes $a$ and $b$.

The normalized intermode correlation parameter
\begin{equation}
J=\frac{\Cov(\hat{n}_a,\hat{n}_b)}{\Delta \hat{n}_a\,\Delta \hat{n}_b}
\end{equation}
evaluates to
\begin{equation}
J=
\frac{\sqrt{RT}\,Q_\xi}
{\sqrt{(R Q_\xi+1)(T Q_\xi+1)}}.
\label{eq:J_main}
\end{equation}

\textcolor{black}{Thus, the intermode correlation is not a free parameter, 
but is completely determined by the intramode 
photon statistics of the input state and the transmittance of the initial beam
splitter BS$_1$.} There is no path entanglement in the probe state $\ket{\eta}$
when the input state $\ket{\xi}$ exhibits Poissionian photon statistics.

Substituting equations~\eqref{eq:QaQb_main} and \eqref{eq:J_main}, 
in \eqref{eqn:Fdd1}, 
\eqref{eqn:Fss1} and \eqref{eqn:Fsd1}
we obtain
\begin{align}
\mathcal{F}_{dd} &= (2T-1)^2
Q_{\xi}N+N, \label{Fdd3}\\
\mathcal{F}_{ss} &=(Q_{\xi}+1)N, \label{Fss3}\\
\mathcal{F}_{ds} &= (2T-1)(Q_{\xi}+1)N. \label{Fds3}
\end{align}
The equations presented above demonstrate that the elements of the 
QFIM are dependent on the Mandel Q-parameter of the input state $\ket{\xi}$.

Further, using equations~\eqref{Fdd3}, \eqref{Fss3} and \eqref{Fds3} 
in the multiparameter Cramér--Rao bound 
\eqref{eq:qcrb}, we obtain
\begin{equation}
\Delta \varphi 
\ge \frac{1}{2\sqrt{T(1-T)N}}.
\label{eq:SNL_main}
\end{equation}
Consequently, the phase sensitivity remains unaffected by the Mandel 
Q-parameter of the input state. Regardless of the photon statistics 
demonstrated by the input state, introducing a vacuum into one port 
confines the phase sensitivity to shot-noise scaling.

When BS$_1$ is balanced, it produces a path symmetric probe state 
independent of the choice of the state $\ket{\xi}$. Taking $T=R=1/2$, 
we have $Q_a=Q_b=Q=Q_{\xi}/2$. The normalized correlation parameter 
for the probe state in this case will be 
\begin{equation}
J=\dfrac{Q_{\xi}/2}{Q_{\xi}/2+1}=\dfrac{Q}{1+Q}.
\end{equation}
Clearly, the probe state does not satisfy the inequality
\eqref{ineq1}, which is required for a path symmetric probe state
to beat SNL.

In arriving at the lower bound \eqref{eq:SNL_main}, relations
\eqref{eq:QaQb_main} and \eqref{eq:J_main} have been utilized.
From which, we infer that, the restriction of phase sensitivity to shot 
noise scaling, when one input is vacuum is due to the dependence of 
normalized correlation parameter $J$ on photon statistics of the input 
state and also due to the dependence of photon statistics of the probe 
state in each mode on photon statistics of the input state. 
Consequently, this make $\Delta \varphi$
independent of the presence of mode entanglement and the 
nonclassical nature of the input state.
%----------------------------------------------------------
\subsection{Quantum coherence approach to no-go theorem}
\label{subsec:coherence_proof}
%----------------------------------------------------------
We now derive the same result using SOCF.
Using the beam-splitter relations (see appendix~\ref{sec:SOCF}), we find
\begin{equation}
g_a^{(2)}=g_b^{(2)}=g_{a,b}^{(2)}=g_{\eta}^{(2)}.
\label{eq:g2_equal}
\end{equation}
Thus, the intermode SOCF equals the intramode SOCF for the
probe state $\ket{\eta}$. 
Moreover, SOCF for the probe state is independent
of the transmittance of the beam splitter BS$_1$. 
Because of this, the result \eqref{eq:g2_equal} also applies to
a balanced MZI, in which case the probe state is path symmetric.
Clearly, the path symmetric probe state does not obey the 
inequality \eqref{ineq:2}, hence the phase sensitivity is no 
better than SNL. 

Further, the SOCF of the probe state $\ket{\eta}$ is equal
to the SOCF of the input state $\ket{\xi}$,
\begin{equation}
g^{(2)}_{\eta} =g^{(2)}_{\xi}= 1 + \frac{Q_\xi}{N},
\label{eq:eta=xi}
\end{equation}
where
\begin{equation}
 g_{\xi}^{(2)}=\frac{\Var(\hat{a}^\dagger \hat{a})_\xi - N + N^2}{N^2}.
\end{equation}
The SOCF is an invariant under the unbalanced beam 
splitter transformation when one of the inputs is vacuum.
The beam splitter does not alter the photon bunching
properties of the state. 

The QFIM elements in terms of coherence function of input
state read
\begin{align}
&\mathcal{F}_{dd} = (2T-1)^2\, (g_{\xi}^{(2)}-1)N^2+N, \label{eqn:Fdd4}\\
&\mathcal{F}_{ss}= (g_{\xi}^{(2)}-1)N^2+N, \label{eqn:Fss4}\\
&\mathcal{F}_{ds}= (2T-1)[(g_{\xi}^{(2)}-1)N^2+N] \label{eqn:Fds4}.
\end{align}

Substituting equations~\eqref{eqn:Fdd4}, \eqref{eqn:Fss4} and \eqref{eqn:Fds4}
in \eqref{eq:qcrb}, one 
obtains the same bound as in \eqref{eq:SNL_main}, which is
independent of the SOCF of the probe state. 
The phase sensitivity is independent on the nature of
photon bunching properties of the probe state when one of
the inputs is vacuum.  
Irrespective of whether the probe is characterized via photon-number 
correlations or optical coherence functions, the phase sensitivity of an unbalanced 
MZI with vacuum in one input port remains shot-noise limited. This result is consistent 
with Ref.~\cite{takeoka2017fundamental}.

Relations \eqref{eq:g2_equal} and \eqref{eq:eta=xi} have been
employed to show that the phase sensitivity scales as shot noise when one input is 
vacuum. We infer that the equality of intermode and intramode SOCF
of the probe state and the invariance of SOCF of the input state under 
beam splitter transformation is what
restricts the phase sensitivity to SNL. We also note that SOCF of the probe state is 
independent of the transmittance of the beam splitter.

\textcolor{black}{We have restricted to use pure states as input, since mixed states cannot perform
better than pure states. The reason is as follows:
A mixed state density matrix $\hat{\rho}$ can be expressed as 
$\hat{\rho}=\sum_i p_i \dyad{\psi_i}$,
with $\sum_i p_i=1$, $0 \le p_i \le 1$, and the set $\{ \ket{\psi_i}\}$ are pure states.
The convexity of QFIM can be expressed as
$\mathcal{F}(\hat{\rho}) \le \sum_i p_i \mathcal{F}(\dyad{\psi_i})$.
One may choose optimal pure state to maximize $\mathcal{F}(\dyad{\psi_i})$ to obtain
$ \mathcal{F}(\dyad{\psi_i}) \le \mathcal{F}_\text{max}$.
Therefore, 
$\sum_i p_i\mathcal{F}(\dyad{\psi_i}) \le \mathcal{F}_\text{max}$
or
$\mathcal{F}(\hat{\rho}) \le \mathcal{F}_\text{max}$
$\implies \mathcal{F}(\hat{\rho})^{-1} \ge \mathcal{F}_\text{max}^{-1}$.
Since $\Sigma \ge \mathcal{F}^{-1}$, the optimal pure state for QFIM is also 
optimal for quantum Cram\'er-Rao bound. This infers that, a mixed state cannot
be better than the best pure state. Hence, considering pure states as input suffices
to maximize phase sensitivity when one input is vacuum. 
In the context of No-go theorem, this implies that if a pure state cannot beat SNL, 
then any mixed state cannot perform any better.}
%-------------------------------------------------------------------------------------------------------------
%-----------------------------------------------------------------------------------------------------------------
\section{Two-mode and single-mode intensity measurement when 
one input is vacuum}
\label{sec:detectionscheme}
In this section, we calculate the phase sensitivity using error propagation
formula for two-mode intensity difference measurement
and single-mode intensity measurement detection schemes, 
when one of the inputs of an unbalanced MZI is vacuum.
While determining phase sensitivity using Quantum Cram\'er-Rao
bound is independent of the phase difference parameter $\varphi$
and Mandel Q-parameter of the input state $Q_\xi$,
determining phase sensitivity by detection schemes is dependent on
$\varphi$ and $Q_\xi$.
We shall show that the phase sensitivity cannot be any better than SNL using 
two-mode and single-mode intensity measurement schemes. We shall also
address the dependence of phase sensitivity on Mandel Q-parameter
of the input state, transmittance of initial beam splitter and phase
difference $\varphi$ and maximize phase sensitivity over these variables.  
%------------------------------------------------------------------------------------------------------------------
\subsection{Two-mode intensity difference measurement}
The phase sensitivity using two-mode intensity difference
measurement obtained for the input state
$\ket{\psi}_\text{in}=\ket{\xi}_a \otimes \ket{0}_b$
is (see appendix~\ref{subsubsec:tmim})
\begin{align}
\Delta \varphi= &
\dfrac{1}{\abs{\sin \omega \, \sin \varphi}\sqrt{N}}
\big\{\sin^2 \varphi +  \nonumber \\
& \cos^2 \varphi [\, \cos^2 \omega+
\sin^2 \omega \,(Q_{\xi}+1)]\big\}^{1/2},
\label{eqn:tm55}
\end{align}
where the phase sensitivity has been expressed in terms
of $Q_\xi$, and $\omega$ is related to transmittance of
initial beam splitter by $T=\cos^2 (\omega/2)$.
To obtain the maximum phase sensitivity for the 
considered input state, $\Delta \varphi$ in \eqref{eqn:tm55} 
must be minimized, which is done
by maximizing its denominator.   
Optimization has to be done by varying three variables,
namely $\varphi$, $\omega$ and $Q_{\xi}$.
Minimizing $\Delta \varphi$ over $\omega$, we obtain 
\begin{equation}
\min_{\omega} \Delta \varphi=\dfrac{\sqrt{\sin^2 \varphi+
\cos^2 \varphi (Q_{\xi}+1)}}{|\sin \varphi|\, \sqrt{N}}.
\label{eqn:56min}
\end{equation}
Equation \eqref{eqn:56min} has been obtained by taking $\omega=\pi/2$,
corresponding to a balanced first beam splitter, using which 
$\sin \omega=1$ in the denominator of equation
\eqref{eqn:tm55}. Further equation \eqref{eqn:56min} is
minimized over the parameter $\varphi$, for $\varphi=\pi/2, 3\pi/2$,
for $\varphi \in [0, 2\pi]$ giving
\begin{equation}
\min_{\omega, \varphi} \Delta \varphi=
\dfrac{1}{\sqrt{N}}.
\label{eqn:57min}
\end{equation}
Hence, in two-mode intensity difference measurement
for phase difference estimation in MZI when 
one of the inputs is vacuum, the optimum transmittance of the
initial beam splitter is $T=1/2$ or $\omega=\pi/2$. Further, the 
optimum values of the phase difference parameter are  
$\varphi=\pi/2, 3\pi/2$. The maximum phase sensitivity achievable
is SNL as seen from equation \eqref{eqn:57min}. The presence of 
$Q_\xi$ in equation \eqref{eqn:tm55} does not help in enhancing
phase sensitivity better than SNL and the maximum phase sensitivity 
is independent of the photon statistics of the input state $\ket{\xi}$. 
%-----------------------------------------------------------------------------------------------------------------
\subsection{Single-mode intensity measurement}
The phase sensitivity using single-mode intensity
measurement obtained for the input state
$\ket{\psi}_\text{in}=\ket{\xi}_a \otimes \ket{0}_b$
is (see appendix~\ref{subsubsec:smi})
\begin{align}
\Delta \varphi & = 
\dfrac{1}{\abs{\sin \omega \, \sin \varphi}\sqrt{N}}
\big\{(Q_{\xi}+1)[\sin^2 \omega\, \cos^2 \varphi \nonumber \\  
-2\,& \sin \omega \, \cos \varphi+1]+\sin^2 \varphi +\cos^2 \omega \, 
\cos^2 \varphi \big\}^{1/2}.
\label{eqn:smim}
\end{align}
Similar to two-mode intensity difference measurement,
the minimization of equation \eqref{eqn:smim} is carried out as follows.

Minimizing equation \eqref{eqn:smim} over $\omega$, we 
obtain
\begin{align}
\min_{\omega} \Delta \varphi & =
\dfrac{1}{\abs{ \sin \varphi}\sqrt{N}}
\big\{(Q_{\xi}+1)[ \cos^2 \varphi \nonumber \\  
&-2\,  \cos \varphi+1]+\sin^2 \varphi \big\}^{1/2}.
\label{eqn:59min}
\end{align}
\textcolor{black}{Equation \eqref{eqn:59min} is obtained by taking
$\omega=\pi/2$.  For $\varphi=0$ and $\varphi=2\pi$, 
implies $\Delta \varphi=0/0$ (indeterminate), and for $\varphi=\pi$, 
$\Delta \varphi \rightarrow \infty$.
Squaring \eqref{eqn:59min} on both sides and simplifying, gives
$ N (\Delta \varphi)^2 = 1 + (Q_{\xi} + 1) \tan^2 (\varphi/2)$.}
\textcolor{black}{Calling $N (\Delta \varphi)^2 = y$ and $(Q_{\xi} + 1)=\kappa$. Then, the 
equation is 
$y = 1 + \kappa \tan^2 (\varphi/2)$.
To minimize $y$ over $\varphi$, consider $\dd {y}/ \dd {\varphi}=0$. This gives,}
\begin{equation*}
\kappa \, \sec^2 \left(\frac{\varphi}{2}\right) \, \tan (\frac{\varphi}{2})=0.
\end{equation*}
\textcolor{black}{Since $\sec (\varphi/2)\neq 0$, either $\tan (\varphi/2)=0$
or $\kappa=0$.} 

\textcolor{black}{When $\kappa=0$, this happens when $Q_{\xi}=-1$, one gets $N(\Delta \varphi)^2=1$
or $\Delta \varphi=1/\sqrt{N}$ for all $\varphi \in [ 0, 2\pi ]$.
When $\tan (\varphi/2)=0$, $\varphi/2 = n\pi$ (with $n \in \mathbb{Z}_0^{+}$) or
$\varphi=0, 2\pi$ since $\varphi \in [ 0, 2\pi ]$. This implies 
$\Delta \varphi=1/\sqrt{N}$ for $\varphi=0, 2 \pi$; for all $Q_{\xi}$.
Unlike in the case of two-mode intensity difference measurement, here the 
phase sensitivity  is maximized for $\varphi=0, 2\pi$.} 
\begin{equation}
\min_{\omega, \varphi} \Delta \varphi=\dfrac{1}{\sqrt{N}}.
\label{eqn:61min}
\end{equation}
It has been shown that using single-mode intensity
measurement attains the quantum Cram\'er-Rao bound and 
the best phase sensitivity for vacuum in one input of 
MZI is obtained for $\omega=\pi/2$, and $\varphi=0, 2 \pi$ 
unlike in the case of two-mode intensity difference measurement
where the phase sensitivity is maximized for $\varphi=\pi/2, 3\pi/2$. 
Alternativley, the phase sensitivity is maximized when $Q_\xi=-1$
irrespective of the parameter value $\varphi$. It is clear that,
even though, in general, phase sensitivity depends on photon
statistics of the input state, it serves no purpose in improving the 
phase sensitivity beyond SNL. 
%---------------------------------------------------------------------------------------------------
\section{Phase shift in single arm case}
\label{sec:pssa}
As stated earlier, the no-go theorem does not apply
when the phase shift is present in only one arm of the 
unbalanced MZI, and phase sensitivity may
go beyond SNL. We shall show here that the phase sensitivity
can achieve precision better than SNL for certain states
when there is vacuum in one of the inputs.
We here follow Ref.~\cite{ataman2020, mishra2022} for
evaluating single parameter quantum Fisher information. 

For the input state $\ket{\psi}_\text{in}=
\ket{\xi}_a \otimes \ket{0}_b$, single parameter quantum 
Fisher information is calculated to be (see appendix~\ref{sec:spqfi})
\begin{equation}
F_\text{sp}=4(1-T)^2\,N\,Q_{\xi}+4(1-T)N.
\label{eqn:Fsp}
\end{equation}
Equation \eqref{eqn:Fsp} gives the lower bound on $\Delta \varphi$ to be
\begin{equation}
\label{phi_Q}
\Delta \varphi \ge \dfrac{1}{\sqrt{4(1-T)^2\,N\,Q_{\xi}+4(1-T)N}}.
\end{equation}
From equation~\eqref{phi_Q}, it is clear that, $\Delta \varphi$ will beat 
SNL  when $Q_{\xi}>1$, that is, the state $\ket{\xi}$ should exhibit 
super-Poissonian photon statistics. 

Equation \eqref{eqn:Fsp} can also be expressed in terms of
SOCF of the state $\ket{\xi}$ as
\begin{equation}
F_\text{sp}=4(1-T)^2\,N^2(g_{\xi}^{(2)}-1)+4(1-T)N.
\label{eqn:Fspg}
\end{equation} 
Utilizing equation~\eqref{eqn:Fspg}, we obtain the lower bound
\begin{equation}
\label{phi_G}
\Delta \varphi \ge \dfrac{1}{\sqrt{4(1-T)^2\,N^2(g_{\xi}^{(2)}-1)+4(1-T)N}}.
\end{equation}
Thus, $\Delta \varphi$ will beat SNL  for states that satisfy 
$g_{\xi}^{(2)}>1$. i.e.,  the input  state $\ket{\xi}$ should exhibit photon
bunching to beat SNL.
When phase shift is present in one arm, phase sensitivity
can scale better than SNL  due to super-Poissonian 
photon statistics or photon bunching property of the 
input state $\ket{\xi}$. 

\textcolor{black}{The phase estimation in MZI for the case of phase shift in single arm 
(asymmetric single parameter) has been well studied using quantum
Cram\'er-Rao bound. The realistic detection schemes which can attain 
this quantum Cram\'er-Rao bound has been reported 
for a number of states using single-mode intensity, intensity difference and homodyne 
detection.~\cite{liu2023enhancement, abdellaoui2024quantum, abouelkhir2025enhancing, 
ataman2018phase, ataman2020, mishra2022}. The measurement scheme attaining 
the Cram\'er-Rao bound depends on the beam splitter transmittivity and value of
phase shift.}
%---------------------------------------------------------------------------------------------------
\section{Conclusions}
\label{sec:conclusions}
In this work, we have investigated the ultimate phase sensitivity of an unbalanced 
MZI when a general pure quantum state is injected into one input 
port and vacuum state into the other, using mode 
correlations and quantum coherence approach regarded as physical resources in
optical metrology.
We have demonstrated that the achievable phase sensitivity remains
restricted to shot noise limit, irrespective of the nonclassical nature of 
the input state.

From the mode correlation analysis, we showed that the intermode correlations 
generated at the beam splitter are completely determined by the intramode 
photon statistics of the input state. Consequently, the phase sensitivity is 
independent of the Mandel Q-parameter of the input state 
and mode entanglement in the probe state.
The quantum coherence-based formulation is used to further establish that 
the second-order coherence function is invariant under the beam-splitter 
transformation when one input is vacuum. This invariance implies that photon 
bunching properties and optical coherence characteristics of the probe state do
not influence the achievable precision. Both approaches consistently lead to the 
same quantum Cram\'er–Rao bound, confirming that the phase sensitivity is 
independent of photon statistics, mode entanglement, and coherence properties 
of the probe.

While phase sensitivity evaluated using quantum Cram\'er-Rao bound
is independent of the phase difference parameter $\varphi$, estimating
phase difference using error propagation formula depends on the phase 
difference parameter. We have used two-mode and single-mode intensity 
measurement schemes to attain the phase sensitivity obtained by quantum 
Cram\'er-Rao to find that the maximum sensitivity happens to be shot noise 
limited. Even though the phase sensitivity here depends on the
photon statistics of the input state they do not help in improving the 
phase precision beyond the shot noise scaling which verifies the no-go theorem.

\textcolor{black}{We have also discussed the physically different scenario of phase shift present 
in single arm case, where the phase is measured with respect to an external phase 
reference. Here, the phase sensitivity can surpass SNL when the input state exhibits 
super-Poissonian photon statistics or photon bunching property. Our finding identifies 
the non-classical resources in the input state leading to quantum advantage.}

\section*{Funding}
This work was supported by the RUAS Seed Money Grant 
(ORI-SG/FMPS/006/2023). 
SA acknowledges financial support from the RUAS Junior Research Fellowship.

\section*{Acknowledgment}
The authors gratefully thank the reviewers for the comments which has helped us in
improving the manuscript.
\end{multicols}
\vspace{1cm}
%\pagebreak
\hrule
\vspace{1cm}
\appendix
\textbf{{\LARGE Appendix}}

\section{Expectation values for the probe state}
\label{evps}
In this section, let us evaluate the expectation values for the probe
state.    
Any arbitrary single mode pure quantum radiation state $\ket{\xi}$
can be expressed in terms of coherent state basis as \cite{takeoka2017fundamental}
\begin{equation}
\ket{\xi}=\int f(\beta) \ket{\beta} \dd[2] \beta.
\end{equation}
The mean photon number in the state $\ket{\xi}$ is
\begin{align}
N=\bra{\xi}\hat{a}^\dagger \hat{a} \ket{\xi} & =\iint f^*(\alpha) f(\beta) \bra{\alpha} 
\hat{a}^\dagger \hat{a} \ket{\beta} \dd[2] \alpha \, \dd[2] \beta \nonumber\\
& = \iint f^*(\alpha) f(\beta) (\alpha^* \beta) \bra{\alpha} \ket{\beta} \dd[2] \alpha \, \dd[2] \beta,
\end{align}
where $\bra{\alpha}\ket{\beta}=\exp(-\frac{1}{2}[|\alpha|^2+|\beta|^2-2\alpha^* \beta])$.
\begin{align}
\bra{\xi}(\hat{a}^\dagger)^2 \, \hat{a}^2 \ket{\xi} = &
\iint f^*(\alpha) f(\beta) \bra{\alpha} (\hat{a}^\dagger)^2 \hat{a}^2 \ket{\beta} \dd[2] \alpha \, \dd[2] \beta \nonumber\\
= & \iint f^*(\alpha) f(\beta) (\alpha^* \beta)^2 \bra{\alpha} \ket{\beta} \dd[2] \alpha \, \dd[2] \beta.
\end{align}
The state $\ket{\xi}\otimes \ket{0}$ after a beam splitter (with reflectance $R$ and
transmittance $T$) transformation
becomes 
\begin{equation}
\hat{B}_T(\ket{\xi}_a \otimes \ket{0}_b)=
\ket{\eta}=\int f(\beta) \ket{\sqrt{T}\beta}_a \otimes \ket{\sqrt{R}\beta}_b \dd[2] \beta. 
\end{equation}
Now, let us calculate expectation values on the state $\ket{\eta}$.
\begin{align*}
\bra{\eta}\hat{a}^\dagger \hat{a} \ket{\eta} = &
\iint f^*(\alpha) f(\beta) \bra{\sqrt{T}\alpha}_a \bra{\sqrt{R}\alpha}_b 
\hat{a}^\dagger \hat{a} \ket{\sqrt{T}\beta}_a \ket{\sqrt{R}\beta}_b \dd[2] \alpha \, \dd[2] \beta \\
= & \iint f^*(\alpha) f(\beta) \bra{\sqrt{T}\alpha}_a \hat{a}^\dagger \hat{a}\ket{\sqrt{T}\beta}_a 
 \bra{\sqrt{R}\alpha}_b \ket{\sqrt{R}\beta}_b \dd[2] \alpha \, \dd[2] \beta \\
= & \iint f^*(\alpha) f(\beta) \left(T\, \alpha^* \beta\right)\bra{\sqrt{T}\alpha}_a \ket{\sqrt{T}\beta}_a 
 \bra{\sqrt{R}\alpha}_b \ket{\sqrt{R}\beta}_b \dd[2] \alpha \, \dd[2] \beta
\end{align*}
It is easy to show that $\bra{\sqrt{T}\alpha} \ket{\sqrt{T}\beta} 
 \bra{\sqrt{R}\alpha}\ket{\sqrt{R}\beta}=\bra{\alpha}\ket{\beta}$.

Therefore,
\begin{align}
\bra{\eta}\hat{a}^\dagger \hat{a} \ket{\eta} = &
T \iint f^*(\alpha) f(\beta) \left(\alpha^* \beta\right)\bra{\alpha}\ket{\beta} 
\dd[2] \alpha \, \dd[2] \beta \nonumber\\
= & T \bra{\xi} \hat{a}^\dagger \hat{a} \ket{\xi}=TN.
\end{align}
\begin{align}
\bra{\eta}(\hat{a}^\dagger)^2 \hat{a}^2 \ket{\eta} = &
\iint f^*(\alpha) f(\beta) \bra{\sqrt{T}\alpha}_a \bra{\sqrt{R}\alpha}_b 
(\hat{a}^\dagger)^2 \hat{a}^2 \ket{\sqrt{T}\beta}_a \ket{\sqrt{R}\beta}_b \dd[2] \alpha \, \dd[2] \beta \nonumber \\
= & \iint f^*(\alpha) f(\beta) \bra{\sqrt{T}\alpha}_a (\hat{a}^\dagger)^2 \hat{a}^2 \ket{\sqrt{T}\beta}_a 
 \bra{\sqrt{R}\alpha}_b \ket{\sqrt{R}\beta}_b \dd[2] \alpha \, \dd[2] \beta \nonumber \\
= & \iint f^*(\alpha) f(\beta) \left(T\, \alpha^* \beta \right)^2 \bra{\sqrt{T}\alpha}_a \ket{\sqrt{T}\beta}_a 
 \bra{\sqrt{R}\alpha}_b \ket{\sqrt{R}\beta}_b\dd[2] \alpha \, \dd[2] \beta \nonumber \\
= & T^2 \iint f^*(\alpha) f(\beta) \left(\alpha^* \beta\right)^2\bra{\alpha}\ket{\beta} \dd[2] \alpha \, \dd[2] \beta \nonumber\\
= & T^2 \bra{\xi}(\hat{a}^\dagger)^2 \hat{a}^2 \ket{\xi}.
\end{align}
Similarly, one can calculate that
\begin{align}
\bra{\eta}\hat{b}^\dagger \hat{b} \ket{\eta} = &  R \bra{\xi} \hat{a}^\dagger \hat{a} \ket{\xi} 
=  R N.\\
\bra{\eta}(\hat{b}^\dagger)^2 \hat{b}^2 \ket{\eta} = &  R^2 \bra{\xi}(\hat{a}^\dagger)^2 \hat{a}^2 \ket{\xi}.
\end{align}

The state 
$\ket{\eta}=\hat{B}_T(\ket{\xi}\otimes \ket{0})$ is not path symmetric 
in general.

Next consider,
\begin{align}
\bra{\eta}\hat{a}^\dagger \hat{a} \, \hat{b}^\dagger \hat{b} \ket{\eta} = &
\iint f^*(\alpha) f(\beta) \bra{\sqrt{T}\alpha}_a \bra{\sqrt{R}\alpha}_b 
\hat{a}^\dagger \hat{a} \,\hat{b}^\dagger \hat{b}\ket{\sqrt{T}\beta}_a 
\ket{\sqrt{R}\beta}_b \dd[2] \alpha \, \dd[2] \beta \nonumber\\
= & \iint f^*(\alpha) f(\beta) \bra{\sqrt{T}\alpha}_a \hat{a}^\dagger \hat{a}\ket{\sqrt{T}\beta}_a 
 \bra{\sqrt{R}\alpha}_b \hat{b}^\dagger \hat{b} \ket{\sqrt{R}\beta}_b \dd[2] \alpha \, \dd[2] \beta \nonumber \\
= & \iint f^*(\alpha) f(\beta) (RT)\left(\alpha^* \beta\right)^2\bra{\sqrt{T}\alpha}_a \ket{\sqrt{T}\beta}_a 
 \bra{\sqrt{R}\alpha}_b \ket{\sqrt{R}\beta}_b \dd[2] \alpha \, \dd[2] \beta \nonumber \\
= & RT \iint f^*(\alpha) f(\beta) \left(\alpha^* \beta\right)^2\bra{\alpha}\ket{\beta} \dd[2] \alpha \, \dd[2] \beta \nonumber\\
= & RT \bra{\xi}(\hat{a}^\dagger)^2 \hat{a}^2 \ket{\xi}.
\end{align}
\begin{table}[htbp]
\centering
\caption{Expectation values for the probe state $\ket{\eta}$
in terms of variance 
and mean photon number of the input state $\ket{\xi}$.}
\begin{tabular}{ccc}
\hline
Quantity & In terms of $\ket{\xi}$ & In terms of variance and mean \\
\hline
 & & \\
$\bra{\eta}\hat{a}^\dagger \hat{a} \ket{\eta}$ & $T \bra{\xi} \hat{a}^\dagger \hat{a} \ket{\xi}$ & $T N$ \\
 & & \\
$\bra{\eta}\hat{b}^\dagger \hat{b} \ket{\eta}$ & $R \bra{\xi} \hat{a}^\dagger \hat{a} \ket{\xi}$ & $R N$ \\
& & \\
$\bra{\eta}(\hat{a}^\dagger)^2 \hat{a}^2 \ket{\eta}$ & $T^2 \bra{\xi} (\hat{a}^\dagger)^2 
\hat{a}^2 \ket{\xi}$ & $T^2 \left(\Var (\hat{a}^\dagger \hat{a})_\xi -N+N^2\right)$ \\
& & \\
$\bra{\eta}(\hat{b}^\dagger)^2 \hat{b}^2 \ket{\eta}$ & $R^2 \bra{\xi} (\hat{a}^\dagger)^2 
\hat{a}^2 \ket{\xi}$ & $R^2 \left(\Var (\hat{a}^\dagger \hat{a})_\xi -N+N^2\right)$ \\
& & \\
$\bra{\eta}\hat{a}^\dagger \hat{a} \, \hat{b}^\dagger \hat{b} \ket{\eta}$ & $R T 
\bra{\xi} (\hat{a}^\dagger)^2 \hat{a}^2 \ket{\xi}$ & $R T \left(\Var (\hat{a}^\dagger \hat{a})_\xi -N+N^2\right)$ \\
 & & \\
\hline
\end{tabular}
\label{table1}
\end{table}
\section{Derivation of $J$ in terms of Mandel Q-parameter}
\label{sec:JandQ}
We shall evaluate Mandel $Q$-parameter and
correlation parameter $J$ for the probe state $\ket{\eta}$.
\begin{align*}
\langle \hat{n}_a \hat{n}_b \rangle 
= & \bra{\eta} \hat{a}^\dagger \hat{a} \hat{b}^\dagger \hat{b} \ket{\eta}\\
= & RT \bra{\xi} (\hat{a}^\dagger)^2 \hat{a}^2\ket{\xi}.\\
\langle \hat{n}_a \rangle = & \bra{\eta} \hat{a}^\dagger \hat{a} \ket{\eta}\\
= & T\bra{\xi} \hat{a}^\dagger \hat{a} \ket{\xi}.\\
\langle \hat{n}_b \rangle = & \bra{\eta} \hat{b}^\dagger \hat{b} \ket{\eta}\\
= & R\bra{\xi} \hat{a}^\dagger \hat{a} \ket{\xi}.
\end{align*}
Covariance of the number operators is 
\begin{align}
\Cov (\hat{n}_a, \hat{n}_b)= & \langle \hat{n}_a \hat{n}_b \rangle-
\langle \hat{n}_a \rangle \langle \hat{n}_b \rangle \nonumber\\
= & RT \left[\bra{\xi} (\hat{a}^\dagger)^2 \hat{a}^2\ket{\xi}- 
\bra{\xi} \hat{a}^\dagger \hat{a} \ket{\xi}^2 \right].
\end{align}
Variance of number operators are
\begin{align*}
\Delta^2 \hat{n}_a = & \langle \hat{n}_a^2 \rangle-\langle \hat{n}_a \rangle^2,\\
\Delta^2 \hat{n}_b = & \langle \hat{n}_b^2 \rangle-\langle \hat{n}_b \rangle^2.
\end{align*} 
\begin{align*}
\langle \hat{n}_a^2 \rangle = & \bra{\eta} (\hat{a}^\dagger \hat{a})^2 \ket{\eta}\\
= & \bra{\eta} (\hat{a}^\dagger)^2 \hat{a}^2 \ket{\eta} + \bra{\eta} \hat{a}^\dagger \hat{a} \ket{\eta} \\
= & T^2\bra{\xi} (\hat{a}^\dagger)^2 \hat{a}^2 \ket{\xi} + T \bra{\xi} \hat{a}^\dagger \hat{a} \ket{\xi}\\
 \langle \hat{n}_a \rangle^2 = & T^2 \bra{\xi} \hat{a}^\dagger \hat{a} \ket{\xi}^2 \\
\Delta^2 \hat{n}_a = & T^2 \bra{\xi} (\hat{a}^\dagger)^2 \hat{a}^2 \ket{\xi} + 
T \bra{\xi} \hat{a}^\dagger \hat{a} \ket{\xi}-T^2 \bra{\xi} \hat{a}^\dagger \hat{a} \ket{\xi}^2.
\end{align*}
Similarly, one gets
\begin{equation*}
\Delta^2 \hat{n}_b =  R^2 \bra{\xi} (\hat{b}^\dagger)^2 \hat{b}^2 \ket{\xi} + 
R \bra{\xi} \hat{b}^\dagger \hat{b} \ket{\xi}-R^2 \bra{\xi} \hat{b}^\dagger \hat{b} \ket{\xi}^2.
\end{equation*}
The Mandel $Q$-parameter for probe state $\ket{\eta}$ along mode $a$ is
\begin{equation}
Q_a=\dfrac{\Delta^2 \hat{n}_a -\langle \hat{n}_a \rangle}{\langle \hat{n}_a \rangle}.
\end{equation}
\begin{equation}
Q_a= \dfrac{T\left[\bra{\xi} (\hat{a}^\dagger)^2 \hat{a}^2\ket{\xi}- 
\bra{\xi} \hat{a}^\dagger \hat{a} \ket{\xi}^2 \right]}{\bra{\xi}\hat{a}^\dagger \hat{a} \ket{\xi}}.
\end{equation}
Using $\bra{\xi} (\hat{a}^\dagger)^2 \hat{a}^2\ket{\xi}=
\Var (\hat{a}^\dagger \hat{a})_\xi-N+N^2$, one gets
\begin{equation}
Q_a=T\left[\dfrac{\Var (\hat{a}^\dagger \hat{a})_\xi}{N}-1 \right]=TQ_\xi.
\label{eqn:Qa}
\end{equation}
Similarly,
\begin{equation}
Q_b=R\left[\dfrac{\Var (\hat{a}^\dagger \hat{a})_\xi}{N}-1 \right]=RQ_\xi.
\label{eqn:Qa}
\end{equation}
$Q_\xi$ is Mandel $Q$-parameter for input state $\ket{\xi}$.
Mandel $Q$-parameters for probe state $\ket{\eta}$ along
mode $a$ and $b$ are related by 
\begin{equation}
\dfrac{Q_a}{Q_b}=\dfrac{T}{R}.
\end{equation}
Correlation parameter $J$ is defined as
\begin{equation}
J=\dfrac{\Cov (\hat{n}_a, \hat{n}_b)}{\Delta \hat{n}_a \, \Delta \hat{n}_b}.
\end{equation}
Correlation parameter for the probe state $\ket{\eta}$ is calculated to be
\begin{equation}
J=\dfrac{RT[\Var (\hat{a}^\dagger \hat{a})_\xi-N]}{\sqrt{(T^2[\Var (\hat{a}^\dagger 
\hat{a})_\xi-N]+TN)(R^2[\Var (\hat{a}^\dagger \hat{a})_\xi-N]+RN)}}.
\end{equation}
This can be expressed in terms of Mandel $Q$-parameters for
the probe state as
\begin{equation}
J=\dfrac{\sqrt{\frac{R}{T}} Q_a}{\sqrt{(Q_a+1)(Q_b+1)}}.
\end{equation}
The correlation parameter $J$ (intermode correlation) depends
on Mandel $Q$-parameters (intramode correlations) for the
probe state $\ket{\eta}$.
 Further, $J$ can be expressed in terms of $Q_\xi$ as
\begin{equation}
J=\dfrac{\sqrt{RT}Q_\xi}{\sqrt{(R\,Q_\xi+1)(T\,Q_\xi+1)}}.
\end{equation}
\section{SOCF for the probe state}
\label{sec:SOCF}
The intramode and intermode SOCF are defined as
\begin{equation}
g_a^{(2)}=\dfrac{\langle (\hat{a}^\dagger)^2 
(\hat{a})^2\rangle}{\langle \hat{n}_a \rangle^2}, 
\quad 
g_b^{(2)}=\dfrac{\langle (\hat{b}^\dagger)^2 
(\hat{b})^2\rangle}{\langle \hat{n}_b \rangle^2}, 
\end{equation}
\begin{equation}
g_{a,b}^{(2)}=\dfrac{\langle \hat{n}_a \hat{n}_b \rangle}{\langle 
\hat{n}_a \rangle \langle \hat{n}_b \rangle}
\end{equation}
Using table (\ref{table1}), the coherence functions of the probe state $\ket{\eta}$
can be expressed in terms of
variance and mean photon number of the input state $\ket{\xi}$.
\begin{align}
&g_a^{(2)}= \dfrac{\Var (\hat{a}^\dagger \hat{a})_\xi -N+N^2}{N^2}\\
&g_b^{(2)}= \dfrac{\Var (\hat{a}^\dagger \hat{a})_\xi -N+N^2}{N^2}\\
&g_{a, b}^{(2)}= \dfrac{\Var (\hat{a}^\dagger \hat{a})_\xi -N+N^2}{N^2}.
\end{align}
We have the result that, 
\begin{equation}
g_a^{(2)}=g_b^{(2)}=g_{a, b}^{(2)}=g^{(2)}.
\end{equation}
%-----------------------------------------------------------------------------------------------------
%-----------------------------------------------------------------------------------------------------
\section{Detection scheme calculations}
\subsection{Two-mode intensity difference measurement}
\label{subsubsec:tmim}
The variance in the difference of the photon number at the 
output of MZI is given by~\cite{mishra2022}
\begin{multline}
\Delta^2 \hat{N}_d=4\sin^2\varphi \, \Delta^2  \hat{J}_x+
4\cos^2\omega\, \cos^2 \varphi \, \Delta^2 \hat{J}_y+
4\sin^2\omega\, \cos^2 \varphi \, \Delta^2 \hat{J}_z-\\
8\sin \varphi \, \cos \varphi \,\sin \omega \, \widehat{\Cov} (\hat{J}_x, \hat{J}_z)-
8\sin \varphi \, \cos \varphi \,\cos \omega \, \widehat{\Cov} (\hat{J}_x, \hat{J}_y)-\\
8 \cos^2 \varphi \,\sin \omega\, \cos \omega \, \widehat{\Cov} (\hat{J}_y, \hat{J}_z),
\end{multline}
where $\widehat{\Cov}(\hat{A}, \hat{B})=
\dfrac{1}{2}\left(\langle \hat{A}\hat{B}\rangle+
\langle \hat{B}\hat{A}\rangle \right)-\langle \hat{A} \rangle \langle \hat{B} \rangle$.
Phase sensitivity using error propagation formula is~\cite{mishra2022}
\begin{equation}
\Delta \varphi=
\dfrac{\Delta \hat{N}_d}{2\abs{\langle \hat{J}_x\rangle \cos \varphi+
\left(\cos\omega \langle \hat{J}_y \rangle+
\sin \omega \langle \hat{J}_z \rangle \right)\sin \varphi}}
\label{eqn:81}
\end{equation}
For the state $\ket{\psi}_\text{in}=\ket{\xi}_a \otimes\ket{0}_b$,
\begin{equation}
\widehat{\Cov}(\hat{J}_x, \hat{J}_y)=0,
\quad
 \widehat{\Cov}(\hat{J}_y, \hat{J}_z)=0,
\quad
\widehat{\Cov}(\hat{J}_x, \hat{J}_z)=0,
\label{eqn:82}
\end{equation}
\begin{equation}
\langle \hat{J}_x \rangle=0,
\quad
\langle \hat{J}_y \rangle=0,
\quad
\langle \hat{J}_z \rangle=\dfrac{N}{2},
\end{equation}
\begin{equation}
\langle \hat{J}_x^2 \rangle=\dfrac{N}{4},
\quad
\langle \hat{J}_y^2 \rangle=\dfrac{N}{4},
\quad
\langle \hat{J}_z^2 \rangle=\dfrac{1}{4}\left[(Q_\xi+1)N+N^2 \right],
\end{equation}
\begin{equation}
\Delta^2 \hat{J}_x=\dfrac{N}{4},
\quad
\Delta^2 \hat{J}_y=\dfrac{N}{4},
\quad
\Delta^2 \hat{J}_z=\dfrac{N}{4}(Q_{\xi}+1).
\label{eqn:85}
\end{equation}
Using \eqref{eqn:82} to \eqref{eqn:85} in \eqref{eqn:81}, one obtains
\begin{equation}
\Delta \varphi=\dfrac{\sqrt{\sin^2 \varphi +\cos^2 \varphi \, \cos^2 \omega+
\sin^2 \omega \, \cos^2 \varphi (Q_{\xi}+1)}}{\abs{\sin \omega \, \sin \varphi}\sqrt{N}}.
\end{equation}
\subsection{Single-mode intensity measurement}
\label{subsubsec:smi}
The photon number operator at one of the outputs of MZI ($b$ mode) is~\cite{mishra2022}
\begin{equation}
\hat{n}'_b=\dfrac{\hat{N}}{2}+\sin \varphi \, \hat{J}_x-
\cos \omega\, \cos \varphi \, \hat{J}_y-
\sin \omega \, \cos \varphi \, \hat{J}_z.
\end{equation}
Its variance is~\cite{mishra2022}
\begin{multline}
\Delta^2 \hat{n}'_b=\dfrac{\Delta^2 \hat{N}}{4}+
\sin^2 \varphi \, \Delta^2 \hat{J}_x+
\cos^2 \omega\, \cos^2 \varphi \, \Delta^2 \hat{J}_y+
\sin^2 \omega \, \cos^2 \varphi \, \Delta^2 \hat{J}_z+\\
\sin^2 \varphi \, \Cov(\hat{J}_x, \hat{N})-
\cos \omega\, \cos \varphi \, \Cov(\hat{J}_y, \hat{N})-
\sin \omega \, \cos \varphi \, \Cov(\hat{J}_z, \hat{N})-\\
2\sin \varphi \, \cos \varphi \,\sin \omega \, \widehat{\Cov} (\hat{J}_x, \hat{J}_z)-
2\sin \varphi \, \cos \varphi \,\cos \omega \, \widehat{\Cov} (\hat{J}_x, \hat{J}_y)-\\
2 \cos^2 \varphi \,\sin \omega\, \cos \omega \, \widehat{\Cov} (\hat{J}_y, \hat{J}_z).
\end{multline}
The partial derivative of $\langle \hat{n}' \rangle$ with respect to $\varphi$ is~\cite{mishra2022}
\begin{equation}
\pdv{\varphi} \langle \hat{n}'_b \rangle=
\langle \hat{J}_x \rangle \cos \varphi+
\cos \omega\, \sin \varphi \langle \hat{J}_y \rangle+
\sin \omega\, \sin \varphi \langle \hat{J}_z \rangle
\end{equation}
Phase sensitivity using single-mode intensity measurement will be
\begin{equation}
\Delta \varphi=
\dfrac{\Delta \hat{n}'_b}{\abs{\pdv*{\langle \hat{n}'_b\rangle}{\varphi}}}.
\label{eqn:90}
\end{equation}
For input state $\ket{\psi}_\text{in}=\ket{\xi}_a \otimes \ket{0}_b$,
\begin{equation}
\Cov(\hat{J}_x, \hat{N})=0,
\quad
\Cov(\hat{J}_y, \hat{N})=0,
\quad
\Cov(\hat{J}_z, \hat{N})=\dfrac{N}{2}(Q_{\xi}+1).
\label{eqn:91}
\end{equation}
Using \eqref{eqn:82} to \eqref{eqn:85} and \eqref{eqn:91} in \eqref{eqn:90},
one obtains after simplification
\begin{equation}
\Delta \varphi=\dfrac{\sqrt{(Q_{\xi}+1)[1+\sin^2 \omega\, \cos^2 \varphi -2\, 
\sin \omega\, \cos \varphi]+\sin^2 \varphi +\cos^2 \omega\, 
\cos^2 \varphi }}{\abs{\sin \omega\, \sin \varphi}\sqrt{N}}.
\end{equation}
%----------------------------------------------------------------------------------------------------------------------------------------
\section{Single parameter quantum Fisher information calculation}
\label{sec:spqfi}
The single parameter quantum Fisher information is evaluated using
the formulae from Ref.~\cite{ataman2020, mishra2022}.
When phase shift is present in only one arm of the MZI, 
$\varphi_a=0$ and $\varphi_b=\varphi$,
the phase shift has to be measured with respect to an external phase reference.
The single parameter quantum Fisher information is 
\begin{align}
F_\text{sp} & =  4\, \Var(\hat{n}_b)\nonumber \\
                      & = \mathcal{F}_{ss}+\mathcal{F}_{dd}-2\mathcal{F}_{sd}.
\end{align}
Using the QFIM elements $\mathcal{F}_{dd}$, $\mathcal{F}_{ss}$ and $\mathcal{F}_{sd}$ in 
the above expression for the input state 
$\ket{\psi}_\text{in}=\ket{\xi}_a\otimes\ket{0}_b$, one obtains
\begin{align}
F_\text{sp} & = 4(Q_b+1)\,N_b\nonumber \\
& = 4(RQ_{\xi}+1)R\, N\nonumber \\
& = 4R^2\, N\, Q_{\xi}+4\, R\, N\nonumber \\ 
& = 4(1-T)^2\,N\, Q_{\xi}+4\, (1-T)\, N
\end{align}
Using $Q_{\xi}=(g_{\xi}^{(2)}-1)N$, the above can be expressed as
\begin{equation}
F_\text{sp}=4(1-T)^2\,N^2(g_{\xi}^{(2)}-1)+4(1-T)N.
\end{equation} 

\hrule
% Bibliography
\begin{multicols}{2}
\printbibliography
\end{multicols}

\end{document}